\documentclass[conference,letterpaper]{IEEEtran}
\usepackage{amsmath,amssymb}
\usepackage{algorithm}
\usepackage{algpseudocode}
\usepackage{graphicx}
\usepackage{xcolor}
\usepackage{enumitem}
\usepackage{pifont}
\usepackage{booktabs}
\usepackage[justification=centering]{caption}
\usepackage[skins]{tcolorbox}
\usepackage[hidelinks]{hyperref}

\newcommand{\ours}[1]{InterviewEvo}
\newcommand{\eg}{\textit{e.g.,} }
\newcommand{\ie}{\textit{i.e.,} }
\hypersetup{
  pdftitle={Practice Makes Perfect: Evolving Requirements Interviewer Agents via Skill Accumulation},
  pdfauthor={Dongming Jin, Zhi Jin, Yaotian Yang, Linyu Li, Zheng Fang, Yuanpeng He, Jia Li, Xiaohong Chen},
  pdfkeywords={Requirements Engineering, Requirements Interviewer, Agent Skills, Self-Evolving Agents}
}

\begin{document}
\title{Practice Makes Perfect: Evolving Requirements Interviewer Agents via Skill Accumulation}
\author{
    \IEEEauthorblockN{Dongming Jin\textsuperscript{1}, Zhi Jin\textsuperscript{1,*}, Yaotian Yang\textsuperscript{2}, Linyu Li\textsuperscript{1},}
    \IEEEauthorblockN{Zheng Fang\textsuperscript{1}, Yuanpeng He\textsuperscript{1}, Jia Li\textsuperscript{3}, Xiaohong Chen\textsuperscript{4}}
    \IEEEauthorblockA{\textsuperscript{1}Peking University, Beijing, China\qquad
                      \textsuperscript{2}Beijing Forestry University, Beijing, China\\
                      \textsuperscript{3}Wuhan University, Wuhan, China\qquad
                      \textsuperscript{4}East China Normal University, Shanghai, China\\
                      \textsuperscript{*}Corresponding author: \href{mailto:zhijin@pku.edu.cn}{zhijin@pku.edu.cn}}
}
\maketitle
\pagestyle{plain}
\thispagestyle{plain}

\begin{abstract}
Requirements elicitation interviews help analysts uncover needs that stakeholders leave implicit. Interviewer agents based on large language models often rely on manually written prompts and can repeat questions or overlook relevant requirements. We present InterviewEvo, a framework that learns questioning strategies through simulated interviews. Given a domain-specific requirements corpus, InterviewEvo synthesizes practice scenarios, samples alternative dialogue trajectories, and edits the best sampled trajectory to address missed requirements. It compares the two trajectories to extract reusable skills that guide subsequent interviews. Across 101 web application scenarios in ReqElicitGym, InterviewEvo elicited 75\% of implicit requirements, compared with 69\% for OntoAgent, the strongest of five baselines. Its turn-discounted key question rate rose from the baseline's 0.59 to 0.66. In a separate study with 12 participants, nine preferred the InterviewEvo session to the OntoAgent session. These results suggest that skills learned in simulated interviews can help agents uncover more implicit requirements and ask relevant questions earlier.
\end{abstract}


\section{Introduction}

Requirements elicitation is one of the fundamental activities in requirements engineering. It aims to uncover stakeholders' implicit requirements through iterative communication~\cite{goguen1993techniques}. Among various elicitation techniques, the requirements elicitation interview is widely recognized as one of the most effective approaches~\cite{shen2025requirements}~\cite{pacheco2018requirements}. However, conducting an effective interview remains challenging in practice. Analysts must carefully design questions and progressively explore implicit requirements through multi-turn dialogues~\cite{zaremba2021towards}. This process is often time-consuming and heavily dependent on the expertise and experience of human analysts~\cite{alshehri2020scenario}~\cite{meth2013state}.

Recent advances in large language models (LLMs)~\cite{xi2025rise} have inspired researchers to explore the use of LLM-based agents to assist requirements elicitation interviews, such as LLMREI~\cite{KornGV25} and mistake-guided interviewing~\cite{shen2025requirements}. In these approaches, LLMs are prompted as interviewer agents to interact with stakeholders through multi-turn conversations~\cite{jin2024mare}. Despite their promise, they rely on manually designed prompts to guide free-form conversations, which often struggle to achieve effective elicitation~\cite{jin2026reqelicitgym}. Diving into the failure cases in test scenarios, we find that these approaches exhibit the following issues. \textbf{(1) Slow early-stage progress.} The initial dialogue turns are often spent on superficial clarification rather than probing high-impact implicit requirement dimensions. \textbf{(2) Mid-dialogue stagnation.} The questioning strategy relies mainly on the immediate dialogue context, leading to unfocused or repetitive questions and slowing the exploration of critical requirements. \textbf{(3) Limited requirement coverage.} By the end of the interview, they uncover only a subset of requirements, leaving many implicit requirements unidentified. Examples of these issues are presented in Section~\ref{sub:motivation}.

We argue that these issues stem from the lack of effective interview skills in current LLM-based interviewer agents. Prior studies~\cite{bano2018learning} have shown that an effective interview requires structured knowledge about which requirement dimensions should be systematically explored and which functional details require further clarification, which are exactly the missing skills reflected in the issues above. For example, an initial requirement description might be \textit{``I want a website that allows me to search for stocks''}. An agent with interview skills would immediately consider key requirement dimensions of web systems (\eg design style) and ask clarifying questions about the search mechanism (\eg filtering options). Without such interview skills, LLM-based agents are likely to only generate ad-hoc questions. Thus, a critical question is raised: how to equip requirements interviewer agents with effective interview skills. A straightforward solution is to manually encode skills into their prompts. However, this approach is inherently difficult, as it is challenging to comprehensively anticipate elicitation strategies through manual prompt design. In practice, we noticed that human analysts acquire interview skills gradually rather than inherently. Junior analysts often struggle to interview effectively at the beginning, but they gradually learn questioning strategies and domain-specific elicitation knowledge through repeated participation in various requirements elicitation projects~\cite{anderson2005cognitive}. Over time, these experiences accumulate into practical skills that enable analysts to explore the requirement space more systematically. This observation suggests that interview skills can also be learned through practice and experience accumulation.

Inspired by the above observation, we propose \ours{}, an experience-driven framework that enables requirements interviewer agents to evolve their interviewing capabilities through automatic scenario practice and skill accumulation. Unlike previous approaches that rely on manually designed prompts, \ours{} allows agents to progressively practice on synthesized scenarios and accumulate skills. Our key motivation is that interviewer agents may acquire interview skills like human analysts. Specifically, \ours{} consists of the following four core stages:

\begin{itemize}[leftmargin=18pt,itemsep=2pt,topsep=2pt]
    \item \textbf{Interview Scenario Synthesis.} Given a domain-specific corpus of requirements, \ours{} automatically constructs a set of requirements elicitation scenarios for practice.
    \item \textbf{Interview Trajectory Collection.} Based on these synthesized scenarios, interviewer agents interact with an oracle user to form a dialogue tree. From this tree, the best trajectory is selected, reflecting its current capability.
    \item \textbf{Ideal Trajectory Construction.} \ours{} designs a trajectory-editing mechanism to construct an ideal trajectory as a learning signal for skill induction.
    \item \textbf{Skill Accumulation and Utilization.} \ours{} compares the current best trajectory with the ideal trajectory to induce skills, which are maintained in a skill bank. During subsequent interviews, an interviewer agent is equipped with the skill bank to generate elicitation questions.

\end{itemize}

We conduct extensive experiments to evaluate \ours{}. (1) We evaluate \ours{} on an academic benchmark (\ie ReqElicitGym~\cite{jin2026reqelicitgym}). We employ two complementary metrics, \ie Implicit Requirements Elicitation Ratio (IRE) and Turn-discounted Key Question Rate (TKQR)~\cite{jin2026ontointerview}. The results show that \ours{} consistently outperforms existing baselines. Specifically, \ours{}
achieves an IRE of 75\%, indicating its strong capability in uncovering stakeholders' implicit requirements. It also improves TKQR by 12\%, demonstrating more efficient and higher-quality questioning strategies. (2) We conduct a real-world elicitation evaluation with human stakeholders. The results show \ours{} can elicit more requirements and provide a better user experience as reflected by higher ratings in coverage, relevance, and naturalness. (3) We conduct ablation studies by removing key design modules (\ie the skill induction and skill maintenance mechanism) from \ours{}. The results demonstrate the individual contributions of each component. (4) We evaluate the transferability of accumulated skills by varying six LLMs as interviewer agents, and analyze the generalization capability to other domains. The results demonstrate strong transferability and robustness. (5) We inspect the accumulated skills to characterize the questioning strategies they encode.

We summarize our contributions in this paper as follows.

\begin{itemize}
    \item We propose \ours{}, the first experience-driven framework that enables requirements interviewer agents to evolve their interview capability through scenario practice and skill accumulation.
    \item To support this framework, we design an automated practice mechanism that synthesizes scenarios and generates trajectories, along with an interview skill design for organizing reusable elicitation knowledge.
    \item We conduct extensive experiments on academic benchmarks and real-world elicitation settings. The results demonstrate the effectiveness of \ours{}.
\end{itemize}

By enabling interviewer agents to accumulate and utilize elicitation experience, \ours{} takes an initial step toward experience-driven requirements engineering agents. We hope this work can inspire future research on experience-driven and self-improving RE agents and contribute to the long-term vision of more intelligent automation in requirements engineering.

\section{Related Work}
In this section, we review the related work on requirements elicitation interviews and agent skill learning.

\subsection{Requirements Elicitation Interviews}
Requirements elicitation is widely regarded as a critical yet challenging activity in requirements engineering~\cite{jones2004software}. It lays the groundwork for accurately capturing stakeholder needs~\cite{ferrari2016ambiguity}. Interviews are one of the most traditional and commonly used requirements elicitation techniques~\cite{wiegers2013software}~\cite{ferrari2016ambiguity}, providing an interactive way to directly engage with stakeholders and ask questions to uncover their needs, preferences, and expectations about a product~\cite{hickey2003elicitation}~\cite{palomares2021state}. During interviews, interviewers ask questions to uncover stakeholder preferences, to clarify ambiguities arising from multiple or conflicting viewpoints~\cite{zowghi2005requirements}, and to reveal tacit knowledge that stakeholders may not explicitly articulate~\cite{ferrari2016ambiguity}. Through this process, analysts gradually derive a set of user requirements~\cite{ferrari2022requirements}. Despite the importance of interviews, conducting effective interviews remains challenging. Stakeholder preferences are often implicit and not directly articulated, making them difficult to uncover without careful questioning~\cite{ferrari2016ambiguity}. To address this challenge, interviewers must possess a range of professional skills, such as interpersonal skills to build rapport with interviewees~\cite{bano2018learning}, domain knowledge and subject matter expertise on the interview topic to ask thought-provoking questions~\cite{bano2018learning}, understand interviewee responses~\cite{ferrari2016ambiguity}, and identify gaps and opportunities to follow up~\cite{hadar2014role}.

With the rapid advancement of LLMs, recent research has started exploring intelligent support for the requirements elicitation interview. One category employs LLMs to assist interview preparation, such as generating interview scripts or question templates~\cite{gorer2023generating}. Another category utilizes LLMs to extract or synthesize requirements from dialogue transcripts~\cite{almeida2025elicitation}. More recently, researchers have begun investigating the possibility of conducting requirements interviews directly with LLM-based agents. Korn et al.~\cite{KornGV25} proposed two prompt-based interview chatbots, LLMREI-long and LLMREI-short. Similarly, Shen et al.~\cite{shen2025requirements} introduced a mistake-guided prompting strategy to improve question quality. In addition, an evaluation environment~\cite{jin2026reqelicitgym} and an ontology-enhanced agent~\cite{jin2026ontointerview} are proposed to assess and improve the interview competence of LLMs. Our work further advances this line of research by addressing the limitations of the current LLM-based interviewer agents. Different from the manually designed prompts in the current interviewer agents, we enable requirements interviewer agents to evolve their interviewing capability through scenario practice and skill accumulation.

\subsection{Agent Skill Learning}
The emergence of capable LLMs has catalyzed rapid progress in agent systems~\cite{wei2026agentic}. A key research direction focuses on enabling agents to learn from past interactions, allowing them to improve performance without incurring the high cost of parameter fine-tuning. Early approaches mainly enhanced agent performance by retrieving and reusing raw execution trajectories~\cite{ZhengWW024}~\cite{zhao2024expel}~\cite{shinn2023reflexion}. However, relying solely on raw trajectories often limits generalization, as the stored experiences remain highly task-specific and difficult to transfer across scenarios. To address this limitation, more recent studies have explored abstracting execution traces into reusable knowledge. Instead of replaying raw trajectories, these methods summarize interaction patterns, workflows, and templates into structured skills
that can guide future actions. For example, several works~\cite{zheng2025skillweaver}~\cite{wang2025inducing}~\cite{wang2024agent} induce high-level workflows and skills from past executions, enabling agents to reuse these abstractions across different tasks and environments.

Despite these advances in general agent systems, experience-driven skill learning remains underexplored in requirements engineering agents. Requirements interviews inherently require interview skills, such as asking targeted follow-up questions and systematically exploring implicit requirements. Without such skills, interviewer agents may generate unfocused questions or fail to probe critical aspects of the requirement space. Existing LLM-based requirements interviewer agents~\cite{KornGV25}~\cite{shen2025requirements}~\cite{jin2026reqelicitgym}~\cite{jin2025iredev} primarily rely on manually designed prompts to inject elicitation knowledge. Such approaches may suffer from incomplete coverage and limited adaptability~\cite{jin2025iredev}, as they cannot fully capture the diverse experiences. In contrast, our work introduces an experience-driven and self-evolving mechanism that enables requirements interviewer agents to accumulate interview skills through scenario practice and trajectory induction.

\section{Background and Motivation Examples}
In this section, we introduce the background of interviewer agents and present a motivating example to illustrate the limitations of existing LLM-based interviewer agents.

\begin{figure}
    \centering
    \includegraphics[width=0.97\linewidth]{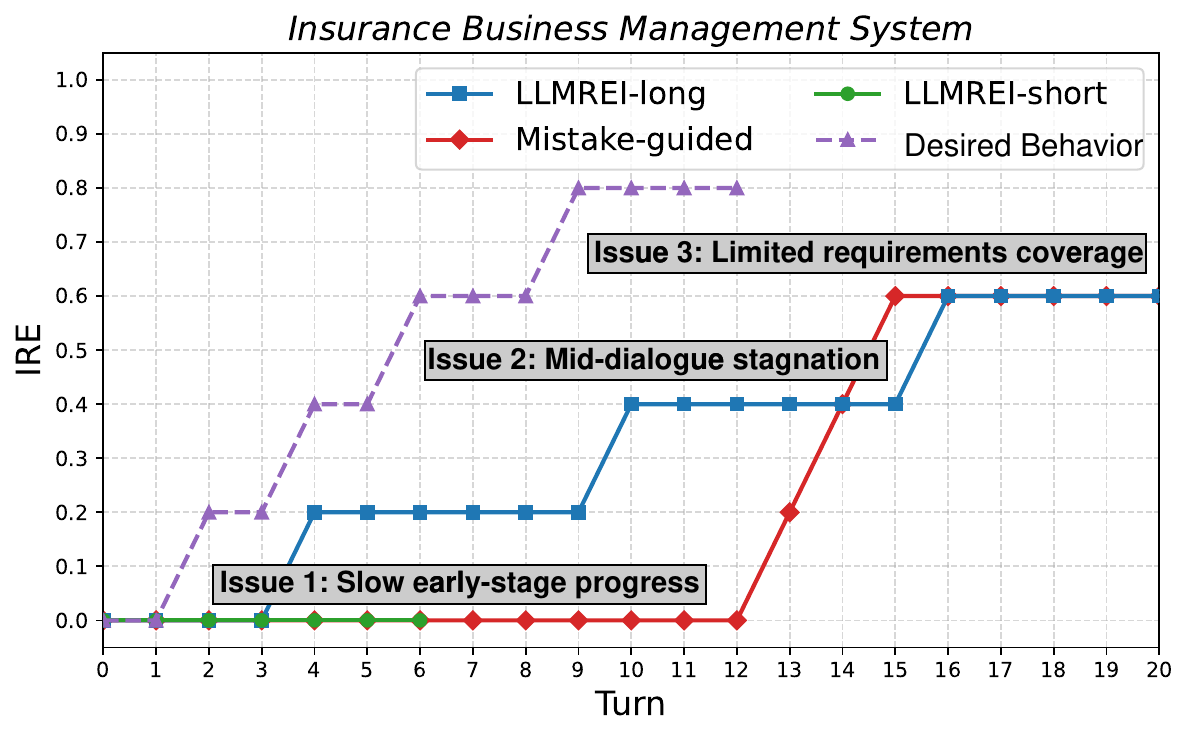}
    \caption{An observed case revealing three common issues of existing interviewer agents. ``Desired Behavior'' denotes the expected behavior of an effective requirements interviewer.}
    \label{fig:motivation}
\end{figure}

\subsection{Interviewer Agents \& Interview Tasks}\label{subsec:task_definition}
In the requirements elicitation interview setting, an interviewer agent interacts with a stakeholder through multi-turn dialogue to uncover implicit requirements. Given an initial requirement description $s$ provided by the stakeholder, the interviewer agent generates questions to guide the interview. At each dialogue turn $i$, the agent produces a question $a_i$ based on the current conversation context, and the stakeholder provides a corresponding response $b_i$. Through this iterative interaction process, the agent progressively explores the requirement space and attempts to elicit additional information. The entire elicitation process can be represented as a dialogue trajectory:
\[
\tau = \{s, (a_1, b_1), (a_2, b_2), \dots, (a_T, b_T)\}
\]
where $T$ denotes the total number of dialogue turns.

In this setting, the questioning capability of an interviewer agent plays a central role in actively exploring the requirement space. Accordingly, each elicitation task~\cite{jin2026ontointerview} consists of three core components: (1) an initial requirement: provides a brief high-level description of the stakeholder's expectations; (2) a set of ground-truth implicit requirements: represents hidden requirements that are not explicitly stated in the initial description but should ideally be uncovered during the interview; and (3) a final requirement specification: summarizes the complete set of requirements after the elicitation process. The effectiveness of a requirements elicitation interview largely depends on how many implicit requirements can be uncovered through the interaction. To quantify this, a prior study~\cite{jin2026reqelicitgym} introduces the Implicit Requirements Elicitation Ratio (IRE), which measures the proportion of implicit requirements successfully elicited during the interview. A higher IRE indicates that the interviewer agent is more effective at uncovering implicit requirements.

\subsection{Motivation Examples} \label{sub:motivation}

After introducing the interviewer agent and defining the interview tasks, we conduct a preliminary experiment to show the issue of existing LLM-based interviewer agents. Specifically, we adopt GPT-5.1 as the base LLM and configure the interviewer agent using three existing approaches (\ie LLMREI-short~\cite{KornGV25}, LLMREI-long~\cite{KornGV25}, and Mistake-guided Prompt~\cite{shen2025requirements}). We evaluate these agents on the ReqElicitGym~\cite{jin2026reqelicitgym}. Surprisingly, these agents are only able to elicit around half or even less of the implicit requirements. LLMREI-short elicits 39\%, LLMREI-long elicits 38\%, and Mistake-guided Prompt elicits 52\%. By further examining the interview processes of these agents with an expected effective interviewer agent (as illustrated in Figure~\ref{fig:motivation}), we identify three major issues that limit the effectiveness of the requirements elicitation interview. We analyze these issues as follows.

\textbf{Slow Early-stage Progress.} As shown in Figure~\ref{fig:motivation}, the IRE of all methods remains at or near zero during the initial dialogue turns (Turns 1--3), and only begins to increase slightly afterward (\eg the mistake-guided approach reaches merely 0.2 at Turn 12). This indicates that early-stage interactions are largely spent on superficial clarification or low-impact questions rather than probing critical requirement dimensions. The interviewer agents fail to prioritize high-yield aspects of the requirement space at the beginning of the interview, resulting in delayed elicitation progress. This reflects the absence of structured interview skills that guide early-stage exploration of key requirement dimensions.

\textbf{Mid-dialogue Stagnation.} After an initial increase, the elicitation progress quickly plateaus. For example, LLMREI-long remains at an IRE of 0.2 from Turns 4 to 9 and only increases to 0.4 at Turn 10, followed by another stagnation phase. This plateau indicates that interviewer agents struggle to sustain effective exploration. Their questioning strategy relies heavily on local dialogue context, resulting in unfocused questions that fail to uncover new information. This behavior suggests a lack of high-level exploration strategies that can guide sustained requirement discovery across turns.

\textbf{Limited Requirements Coverage.} The final IRE achieved by all methods remains relatively low, plateauing around 0.6. This suggests that a significant portion of implicit requirements remains undiscovered. Despite some late-stage improvements (\eg Mistake-guided prompting rapidly increases after Turn 13), the agents fail to systematically cover diverse requirement types. This indicates the absence of reusable, coverage-oriented skills for ensuring comprehensive exploration of the entire requirement space.

These observations motivate the need for a mechanism that enables requirements interviewer agents to learn and accumulate interview skills, facilitating systematic exploration of requirement dimensions.

\section{Approach}
In this section, we present \ours{}, an experience-driven framework that enables requirements interviewer agents to evolve their interviewing capability. We first present the overview of our \ours{} and describe the details in the following sections, including four core stages and implementation details.

\subsection{Overview}
\begin{figure*}
    \centering
    \includegraphics[width=0.99\linewidth]{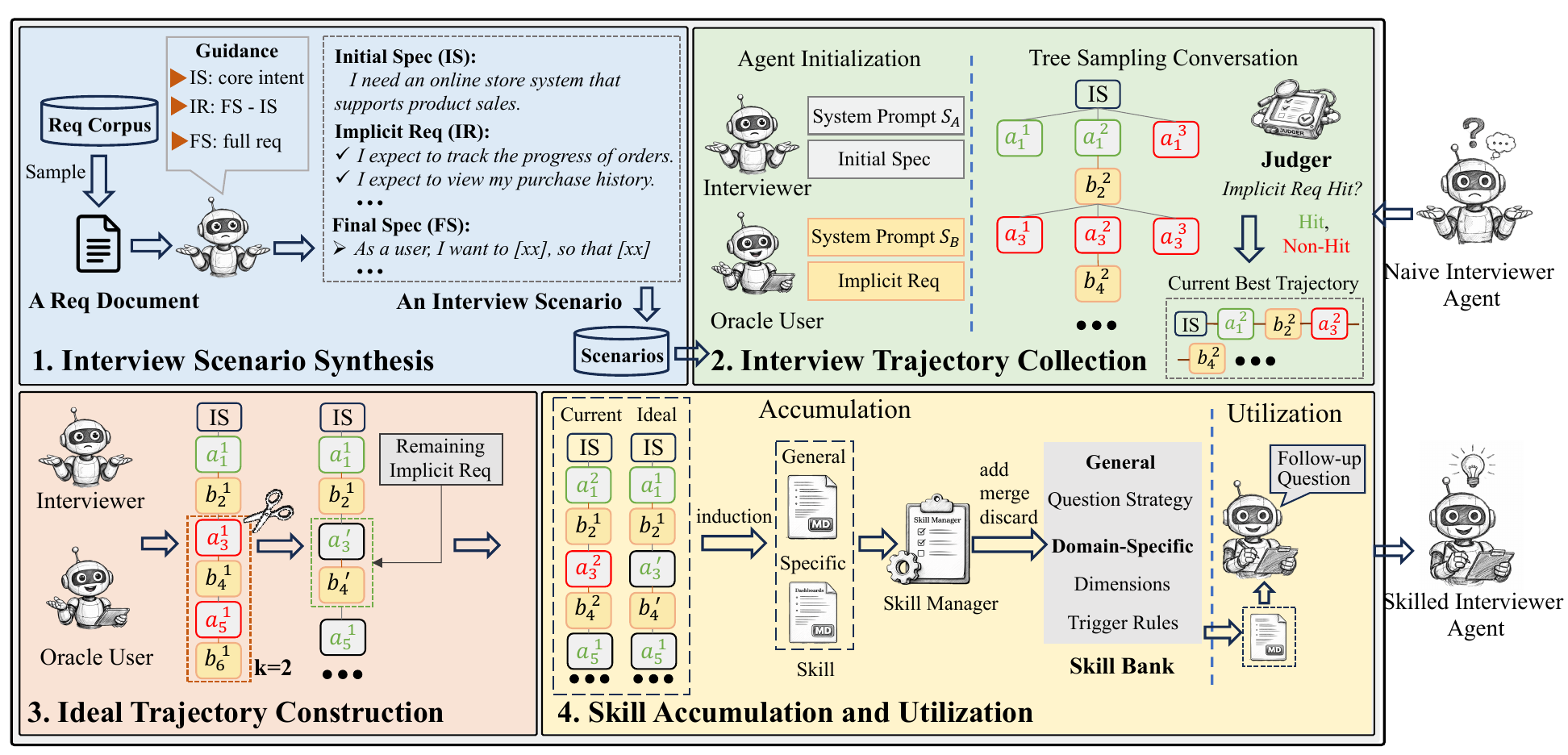}
    \caption{An overall pipeline of \ours{}. Our framework involves four stages: \ding{182} synthesizing requirements interview scenarios from a requirements corpus; \ding{183} collecting the interview trajectories and evaluating them to select the current best trajectory; \ding{184} constructing an ideal dialogue trajectory via editing; \ding{185} inducing skills to build a bank and equipping interview agents with the bank. We note the turns in green boxes elicit the implicit requirements while the ones with red boxes do not. }
    \label{fig:overview}
\end{figure*}

Unlike traditional approaches that rely on manually designed prompts to guide interviewer agents, \ours{} is built upon an experience-driven paradigm in which elicitation capability is gradually acquired through practice and skill accumulation. The core idea is to enable interviewer agents to automatically learn from past interviews and transform these experiences into reusable interview skills. To support this idea, \ours{} introduces an automated practice mechanism that continuously improves the agent's interviewing capability. Figure~\ref{fig:overview} illustrates the overall pipeline of \ours{}. \ding{182} \textbf{Interview Scenario Synthesis.} For the requirements description of each software system in a given corpus, \ours{} automatically constructs interview scenarios that simulate requirements elicitation settings for subsequent practice. \ding{183} \textbf{Interview Trajectory Collection.} For each scenario, we sample multiple conversation trajectories to form a dialogue tree. Each intermediate turn is evaluated, and the best trajectory is selected to represent the current capability of the interviewer agent. \ding{184} \textbf{Ideal Trajectory Construction.} To facilitate skill acquisition, we design a trajectory-editing mechanism to construct an ideal trajectory for each scenario. \ding{185} \textbf{Skill Accumulation and Utilization.} By comparing the current best trajectory with the ideal trajectory, \ours{} abstracts reusable interview skills and maintains a skill bank, which can be loaded to guide follow-up question generation. Finally, equipping a naive interviewer agent with this bank transforms it into a skilled interviewer capable of conducting more effective elicitation.

\subsection{Interview Scenario Synthesis}
To support the practice mechanism, the interviewer agent requires a collection of interview scenarios. Such scenarios are difficult to obtain in the real world, as requirements interviews are rarely recorded and publicly available. Instead, publicly available requirements documents are more accessible. Therefore, this stage aims to synthesize a set of elicitation interview scenarios based on a corpus of requirements documents.

Following the definition of interview tasks in Section~\ref{subsec:task_definition}, an interview scenario is defined as:
\[
\{\textit{Initial Spec}, \textit{Implicit Req}, \textit{Final Spec}\}.
\]

\ours{} constructs these components through prompt-based generation guided by a set of explicit principles based on high-performing models (\eg GPT-4o). Specifically, the \textit{Final Spec} is constructed by rewriting the original requirement document into a set of user stories. The \textit{Initial Spec} is derived from the \textit{Final Spec} under the principle that the core functional intent of the system should be preserved, while detailed requirement information is intentionally omitted.
The \textit{Implicit Req} is constructed under the principle that it consists of elements present in the \textit{Final Spec} but absent or under-specified in the \textit{Initial Spec}.

\subsection{Interview Trajectory Collection}
After constructing interview scenarios, \ours{} collects conversation trajectories through simulated interactions between an interviewer agent and an oracle user. This stage aims to explore diverse questioning behaviors and identify the current best elicitation trajectories, which reflect the capability boundary of the interviewer agent.

\textbf{Agent Initialization.} Before the interview begins, the interviewer agent is initialized with the \textit{Initial Spec} of the scenario as the starting dialogue context. Meanwhile, the oracle user has access to the \textit{Implicit Req} and answers questions based on it. This asymmetric information setup mimics realistic requirements interviews, where the user possesses implicit requirements that the interviewer must gradually uncover through questioning.

\textbf{Tree Sampling.} To explore diverse questioning behaviors, we adopt a tree sampling strategy~\cite{yao2023tree} to generate multiple candidate conversation trajectories. Formally, let $C_{i-1}$ denote the dialogue context before turn $i$. At each turn, the interviewer agent samples a set of $d$ candidate questions: \[
\{a_i^1, a_i^2, \dots, a_i^d\} \sim P(a_i \mid C_{i-1}).
\]
Each sampled question corresponds to a branch in the dialogue tree. To avoid exponential growth of the tree, one candidate question $a_i^j$ is randomly selected to continue the main dialogue trajectory, producing the updated context $C_i = C_{i-1} \cup a_i^j$. Meanwhile, the remaining sibling nodes $\{a_i^{j'} \mid j' \neq j\}$ are preserved as alternative branches in the conversation tree. The selected question is then sent to the oracle user, which generates a response based on \textit{Implicit Req}. By iteratively repeating this process across multiple turns, \ours{} constructs a conversation tree in which each root-to-leaf path represents a candidate interview trajectory. The sampling process continues until one of the following conditions is met: (1) the dialogue reaches a predefined maximum number of turns, or (2) the interviewer agent decides to terminate the interview.

\textbf{Turn Evaluation.} To identify effective elicitation trajectories among the explored dialogue trees, we introduce an LLM-based judge module that evaluates whether each dialogue turn successfully elicits previously undiscovered implicit requirements. Specifically, the judge compares the turn with the remaining \textit{Implicit Req} and labels it hit or not hit. Based on these labels, \ours{} computes the total number of implicit requirements elicited by each candidate trajectory and selects the best trajectory, which reflects the capability boundary of the current interviewer agent and serves as the reference trajectory for the skill accumulation stage.

\subsection{Ideal Trajectory Construction}
The goal of this stage is to construct an ideal dialogue trajectory that provides a clear learning signal for subsequent skill induction. To achieve this, we design a trajectory-editing mechanism to synthesize such trajectories, as illustrated in Algorithm~\ref{alg:ideal_trajectory}. Specifically, the interviewer agent interacts with the oracle user to generate a question–answer pair, while the judge module determines whether a new implicit requirement has been successfully elicited at each turn. If a new implicit requirement is elicited, the dialogue proceeds normally. Otherwise, the miss counter $n_{\mathrm{miss}}$ is increased. When the number of consecutive misses reaches a predefined threshold $k$, the current trajectory is edited by pruning recent ineffective turns, and a random implicit requirement is selected as a hint $\mathcal{L}$ to guide the next question. This operation redirects the conversation toward uncovering the remaining requirements. Through this iterative process of dialogue generation, evaluation, and trajectory editing, \ours{} gradually constructs an ideal trajectory. In the subsequent stage, this trajectory will be compared with the best-performing sampled trajectory to induce interview skills.

\subsection{Skill Accumulation and Utilization}
This stage aims to accumulate interview skills from practice trajectories and maintain them in a structured skill bank.

\textbf{Skill Design and Induction.} To systematically model interview experience, we categorize interview skills into two types: general skills and domain-specific skills. General skills represent interview strategies that are applicable across application domains. They include dimension pivot criteria, termination criteria, and common questioning patterns such as clarifying vague requirements or probing newly mentioned features. Domain-specific skills capture strategies that are specific to a domain. These skills describe which requirement dimensions should be explored in the domain and what follow-up questions should be asked when users mention certain concepts. Following this skill design, \ours{} induces interview skills by analyzing the trajectories generated in the previous stage. Specifically, the interviewer agent is prompted to compare the current best trajectory and the ideal trajectory to induce general and domain-specific skills.

\textbf{Skill Maintenance and Utilization.}
All induced skills are maintained in a skill bank managed by a skill manager. When a new skill is induced, we prompt an LLM (\ie Skill Manager) to compare the new skill with existing skills in the bank and decide how the bank should be updated (\ie add, merge, or drop). During interviews, the interviewer agents load both general skills and corresponding domain-specific skills into their system prompt. These skills guide the interviewer agent when generating follow-up questions, helping it conduct more structured and effective requirement elicitation.

\begin{algorithm}[t]
\caption{Ideal Trajectory Construction}
\label{alg:ideal_trajectory}
\small
\begin{algorithmic}[1]
\State \textbf{Input:} \textit{Implicit Req} $\mathcal{R}$, max turns $T$, edit threshold $k$
\State \textbf{Output:} Ideal dialogue trajectory $\tau$
\State $\tau \leftarrow \varnothing,\; \mathcal{L} \leftarrow \varnothing,\; n_{\mathrm{miss}} \leftarrow 0,\; t \leftarrow 0$ \Comment{init}
\While{$t < T \land \mathcal{R} \neq \varnothing$}
    \If{$n_{\mathrm{miss}} \geq k$}
        \State $\tau \leftarrow \textsc{EditTrajectory}(\tau)$ \Comment{prune recent ineffective turns}
        \State $n_{\mathrm{miss}} \leftarrow 0$ \Comment{reset miss counter}
        \State $t \leftarrow t - k$ \Comment{update turn index}
        \State $i^\star \leftarrow \textsc{SelectImplicit}(\mathcal{R})$
        \State $\mathcal{L} \leftarrow \{i^\star\}$ \Comment{use unelicited requirement as hint}
    \EndIf

    \State $u \leftarrow \textsc{DialogTurn}(\mathcal{L})$ \Comment{generate interviewer–user turn}
    \State $\tau \leftarrow \tau \cup \{u\}$ \Comment{append turn to trajectory}
    \State $\mathcal{R} \leftarrow \textsc{UpdateRemaining}(\mathcal{R})$
    \If{$\textsc{Judge}(u)$ is hit}
        \State $n_{\mathrm{miss}} \leftarrow 0$
    \Else
        \State $n_{\mathrm{miss}} \leftarrow n_{\mathrm{miss}} + 1$
    \EndIf
    \State $\mathcal{L} \leftarrow \varnothing$
    \State $t \leftarrow t + 1$
\EndWhile
\end{algorithmic}
\end{algorithm}

\subsection{Implementation Details}
We implement \ours{} using GPT-5.1 to accumulate skills. The model is used for scenario synthesis, interview trajectory collection, skill induction, skill maintenance, and the judge module operations. Different decoding strategies are applied at different stages. For interview scenario synthesis, we set the temperature to 0.0 and top-$p$ to 1.0 to ensure relatively stable outputs. For interview trajectory generation during tree sampling, we increase the temperature to 0.7 with top-$p$ set to 0.9 to encourage diverse questioning behaviors. The maximum output length for all LLM calls is set to 4096 tokens. For tree sampling, the number of candidate questions per turn $d$ is set to 3. The maximum interview length $T$ is set to 20 turns. For ideal trajectory construction, the editing threshold $k$ is set to 1, meaning that trajectory editing is triggered once an ineffective turn occurs. Due to space limitations, the full prompts are provided in a dedicated file in the replication package~\cite{web:code}, including prompts for scenario synthesis, the judge module, skill induction, and skill management.

\section{Experimental Setups}\label{sec:setup}
In this section, we describe the details of our experiment, including research questions, datasets, metrics, and baselines.

\subsection{Research Questions}
To evaluate the performance of \ours{}, we conduct a study to answer the following six research questions (RQs):

\textbf{RQ1: How does \ours{} perform on academic benchmarks compared to existing interviewer agents?} Following a previous study~\cite{jin2026ontointerview}, we apply \ours{} to ReqElicitGym~\cite{jin2026reqelicitgym} and compare it with baselines. In experiments, we select GPT-5.1 as the base LLM. The performance across different LLMs will be further examined in RQ4.

\textbf{RQ2: How effective is \ours{} in a real-world elicitation setting with human stakeholders?} The academic benchmark relies on simulated stakeholders, which may exhibit a gap from real users~\cite{ferrari2022requirements}. To further demonstrate the effectiveness of \ours{}, we evaluate its performance through a human evaluation with real stakeholders. The full experimental protocol is detailed in Section~\ref{subsec:human_setup}.

\textbf{RQ3: What is the impact of the skill induction and skill maintenance mechanisms on the interview competence of agents in \ours{}?} The skill induction mechanism (\ie comparing the current best trajectory with the ideal trajectory) and the skill maintenance mechanism play important roles in \ours{}. To examine the effectiveness of these design components, we conduct ablation studies by removing key elements (\ie the current best trajectory, the ideal trajectory, and the skill maintenance mechanism).

\textbf{RQ4: Are the skills accumulated by \ours{} transferable across different LLMs?} The accumulated interview skills in \ours{} are expected to capture reusable elicitation knowledge that is not tied to a specific base LLM. To evaluate the transferability of these skills, we apply accumulated skills by GPT-5.1 to interviewer agents built on other base LLMs (as shown in Table~\ref{tab:rq4}).

\textbf{RQ5: Can \ours{} accumulate effective interview skills in another software domain?} The ReqElicitGym used in the above RQs focuses on the web domain. To examine the generalizability of \ours{}, we construct a new dataset for desktop-utility software and evaluate it on this domain. The dataset details are provided in Section~\ref{subsec:dataset}.

\textbf{RQ6: What are the characteristics of the interview skills accumulated by \ours{}?} The accumulated skills play a central role in improving the elicitation capability of interviewer agents. To better understand these skills, we examine examples of general and domain-specific skills in the skill bank.

\subsection{Benchmark and Requirements Corpus}\label{subsec:dataset}
We evaluate \ours{} on two benchmarks, \ie ReqElicitGym and DuElicitGym. ReqElicitGym is an existing requirements interview benchmark for the web domain. DuElicitGym is a new desktop-utility benchmark constructed in this paper. Besides, we use separate requirements corpora for skill accumulation.

\textbf{ReqElicitGym.} We conduct our main experiments upon ReqElicitGym~\cite{jin2026reqelicitgym}, which has also been used in a recent study on interviewer agents~\cite{jin2026ontointerview}. ReqElicitGym is an interactive and automated evaluation environment designed to assess interview competence in conversational requirements elicitation. It contains 101 web application scenarios spanning 10 application types. Each scenario consists of an underspecified initial requirements description, a complete requirements specification, and a set of manually annotated implicit requirements. In addition, it provides a simulated interactive oracle user and a task evaluator that automatically determines whether an implicit requirement has been successfully elicited.

\textbf{DuElicitGym.} For experiments on the desktop-utility domain (RQ5), we construct a small-scale dataset named DuElicitGym based on PURE~\cite{ferrari2017pure}, which is a public collection of natural-language requirements documents. Specifically, we select three open-source desktop utilities from PURE: \emph{KeePass} (password management), \emph{PeaZip} (file compression), and \emph{Split-Merge} (file splitting and merging). For each software, we extract a set of implicit requirements from its requirements specification and derive an underspecified initial description as the brief presented to the simulated stakeholder. To make full use of the small-scale dataset, we adopt a leave-one-out protocol: in each run, one software is held out as the evaluation scenario while the remaining two serve as the requirements corpus for skill accumulation. We repeat this procedure three times so that each software is evaluated once.

\textbf{Requirements Corpus for Skill Accumulation.} For skill accumulation in the web domain, we use the training set of WebGen-Bench~\cite{lu2025webgen} as the requirements corpus, which contains 6,667 website generation requirement descriptions. To control computational cost and reflect the efficiency of \ours{}, we randomly sample 84 websites from the corpus, with 4 websites drawn for each application type. Since all evaluation scenarios in ReqElicitGym are derived from the test set of WebGen-Bench, this design ensures a strict separation between skill accumulation and evaluation data. For the desktop-utility domain, the skill accumulation corpus follows the leave-one-out protocol described above.

\subsection{Evaluation Metrics}
We employ two complementary metrics to evaluate the performance of interview agents, \ie Implicit Requirements Elicitation Ratio (IRE) and
Turn-discounted Key Question Rate (TKQR)~\cite{jin2026ontointerview}~\cite{jin2026reqelicitgym}. IRE measures overall elicitation coverage of implicit requirements, while TKQR evaluates questioning efficiency by emphasizing question ordering. These metrics capture both the effectiveness and efficiency of elicitation interviews.

\textbf{Implicit Requirements Elicitation Ratio (IRE).} Let $\mathcal{R}$ denote the set of ground-truth implicit requirements associated with a scenario, and let $\hat{\mathcal{R}}_{\le T}$ denote the subset of implicit requirements that are successfully identified by the interviewer within the first $T$ dialogue turns. The metric is defined as:
\begin{equation}
\mathrm{IRE} = \frac{|\hat{\mathcal{R}}_{\le T}|}{|\mathcal{R}|}.
\end{equation}

A higher IRE indicates that the interviewer agent is able to elicit a larger portion of the implicit requirements.

\textbf{Turn-discounted Key Question Rate (TKQR).} TKQR further considers questioning efficiency by rewarding early elicitation of key implicit requirements and penalizing delayed questioning. Let $n$ denote the number of dialogue turns until the interviewer stops asking questions, and let $K = |\mathcal{R}|$ be the total number of implicit requirements in a scenario. A hit indicator sequence $H=(h_1,\dots,h_n)$ is constructed, where $h_i=1$ if a previously undiscovered implicit requirement is elicited at turn $i$, and $h_i=0$ otherwise. Based on this sequence, the discounted cumulative gain is defined as:
\begin{equation}
\mathrm{DCG}_n = \sum_{i=1}^{n} \frac{h_i}{\log_2(i+1)}.
\end{equation}
To allow fair comparison across scenarios, an ideal discounted cumulative gain is computed as:
\begin{equation}
\mathrm{IDCG}_n = \sum_{i=1}^{\min(n,K)} \frac{1}{\log_2(i+1)}.
\end{equation}
The TKQR is then obtained by normalizing the discounted gain:
\begin{equation}
\mathrm{TKQR} = \frac{\mathrm{DCG}_n}{\mathrm{IDCG}_n}.
\end{equation}

TKQR ranges in $[0,1]$, where higher values indicate that the interviewer tends to reveal key implicit requirements earlier.

\subsection{Baselines}

We evaluate \ours{} against five current LLM-based interviewer agents from four recent studies~\cite{KornGV25, shen2025requirements, jin2026reqelicitgym,jin2026ontointerview}. These baselines represent different agent prompting design strategies, and all rely on manually designed prompts.

\textbf{General Prompt.} This baseline is derived from the empirical study in ReqElicitGym~\cite{jin2026reqelicitgym}. It simply instructs the LLM to act as a requirements interviewer and continuously ask questions to uncover the stakeholder's implicit requirements.

\textbf{LLMREI-short.} This baseline adopts the zero-shot prompting proposed by LLMREI~\cite{KornGV25}. It instructs the LLM to act as a requirements elicitation assistant (\ie GPTREI) that explores stakeholders' business needs while maintaining a concise interview style.

\textbf{LLMREI-long.} This baseline implements the least-to-most prompting introduced in LLMREI~\cite{KornGV25}. It provides a detailed interview cookbook (\eg checklist) that structures the elicitation process into multiple stages, \eg feature identification and detailed requirement exploration.

\textbf{Mistake-guided Prompt.} This baseline is derived from the mistake-guided question generation framework~\cite{shen2025requirements}. The interviewer agent is provided with a predefined interviewer mistake criterion and is instructed to generate a follow-up question.

\textbf{OntoAgent.} This baseline is derived from a recent ontology-guided interviewer agent~\cite{jin2026ontointerview}. It constructs an experience ontology from domain-specific requirements descriptions and performs ontology-guided operations to identify relevant concerns and generate elicitation questions.

\subsection{Setup for the Human Evaluation}\label{subsec:human_setup}
The details of the human evaluation in a real-world elicitation setting (RQ2) are as follows.

\textbf{Study Preparation.} We recruit 12 participants of mixed academic seniority from computer science backgrounds, including 4 undergraduate, 4 master, and 4 doctoral students. We adopt two scenarios from the LLMREI study~\cite{KornGV25}, \ie Hair Salon and Ski Resort, which cover everyday-service domains familiar to all participants. Considering participant fatigue, we compare \ours{} only with the strongest baseline from RQ1. To facilitate participant interaction, we developed a unified chat GUI interface~\cite{web:code} that integrates both methods with anonymized labels, so that participants cannot distinguish the two methods by their appearance.

\textbf{Blind Evaluation Protocol.} We adopt a within-subject~\cite{charness2012experimental}, double-blind design in which each participant interacts with both methods across the two scenarios. To mitigate learning and fatigue effects, scenarios and methods are assigned via a Latin-square scheme~\cite{grant1948latin} that balances scenario order and method order\footnote{The full participant-scenario-method assignment matrix is available in our replication package~\cite{web:code}.}. After each interview session, the participant fills out a questionnaire that lists the elicited requirements and the missed requirements, and rates the interview along three dimensions (\ie coverage, relevance, and naturalness) on a 5-point Likert scale. After both sessions, a 10-minute preference interview is conducted in which the participant reports the better and worse sessions with free-text justifications. As all measurements are self-reported, the double-blind and within-subject design ensures that reporting bias is balanced across the two methods.

\section{Experimental Results}\label{sec:result}

\subsection{RQ1: Performance on Academic Benchmarks}

To answer RQ1, we first compare the results of \ours{} with five baselines. The comparison evaluates the performance improvements of \ours{} in terms of IRE and TKQR on ReqElicitGym. The detailed results are reported in Table~\ref{tab:rq1}.

The results show that \ours{} consistently outperforms all baselines. Specifically, \ours{} achieves an IRE of 0.75 and a TKQR of 0.66, representing relative improvements of 9\% and 12\% over the best-performing baseline, respectively. These gains are consistent across the 101 scenarios rather than driven by a few outliers ($p < 0.01$ and $p < 0.05$)\footnote{We use paired Wilcoxon
signed-rank tests.}. Among the baselines, OntoAgent stands out as the strongest competitor by structuring the interview experience into an ontology, which can be viewed as one form of interview skills. \ours{} further improves performance by accumulating richer and more diverse skills through practice on fewer than 100 synthesized scenarios. Notably, \ours{} not only enhances the agent's ability to explore implicit requirements, but also enables it to ask key questions earlier in the interview process, demonstrating both the effectiveness and efficiency of our skill accumulation mechanism.

\begin{table}[t]
    \centering
    \caption{Overall effectiveness on ReqElicitGym. $^*$ and $^{**}$ denote $p<0.05$ and $p<0.01$ over the strongest baseline.}
    \begin{tabular}{lcc}
    \toprule
    \textbf{Approach} & \textbf{IRE} & \textbf{TKQR} \\
    \midrule
    General Prompt & 0.13 & 0.09 \\
    LLMREI-short (RE'25) & 0.39 & 0.49 \\
    LLMREI-long (RE'25) & 0.38 & 0.09 \\
    Mistake-guided Prompt (RE'25) & 0.52 & 0.48 \\
    OntoAgent (RE'26) & 0.69 & 0.59 \\
    \midrule
    \textbf{\ours{} (Ours)} & \textbf{0.75$^{**}$ ($\uparrow$ 9\%)} & \textbf{0.66$^{*}$ ($\uparrow$ 12\%)} \\
    \bottomrule
    \end{tabular}
    \label{tab:rq1}
\end{table}

\begin{table}[t]
    \centering
    \footnotesize
    \setlength{\tabcolsep}{3pt}
    \caption{Evaluation results with human stakeholders. $^*$ and $^{**}$ denote $p<0.05$ and $p<0.01$ over OntoAgent.}
    \begin{tabular}{lcccc}
    \toprule
    \textbf{Method} & \textbf{Elicited/Missed} & \textbf{Coverage} & \textbf{Relevance} & \textbf{Naturalness} \\
    \midrule
    OntoAgent & 11.5 / 4.5 & 3.4 $\pm$ 0.8 & 3.5 $\pm$ 0.7 & 3.8 $\pm$ 0.6 \\
    \textbf{\ours{}} & \textbf{14.0 / 2.0$^{**}$} & \textbf{4.1$^{*}$ $\pm$ 0.6} & \textbf{4.0$^{*}$ $\pm$ 0.7} & \textbf{4.2$^{*}$ $\pm$ 0.5} \\
    \bottomrule
    \end{tabular}
    \label{tab:rq2_human}
\end{table}

\subsection{RQ2: Performance with Human Stakeholders}

To answer RQ2, we recruit 12 participants and compare \ours{} with the strongest baseline from RQ1 (\ie OntoAgent), as described in Section~\ref{subsec:human_setup}. The detailed results are reported in Table~\ref{tab:rq2_human}.

The results consistently confirm that \ours{} outperforms OntoAgent in real-world elicitation. \ours{} elicits more with fewer omissions ($p < 0.01$). This suggests that the accumulated skills help \ours{} probe aspects that OntoAgent tends to overlook. In addition, \ours{} receives consistently higher Likert scores on all three dimensions ($p < 0.05$), indicating that the gain is not only about quantity but also about how participants perceive the interview itself. Moreover, 9 out of 12 participants prefer the sessions conducted with \ours{}, indicating a robust participant-perceived advantage rather than session-level noise. Free-text justifications give intuition for this preference. For example, P3 commented that \ours{} \textit{``actually follows up on what I just said and asks about things I hadn't thought of, like cancellation rules,''} while P7 described OntoAgent as \textit{``feeling scripted, like going through a checklist rather than a conversation.''} Together, these results suggest that the elicitation gains of \ours{} observed on the academic benchmark also hold when interacting with real human stakeholders.

\subsection{RQ3: Ablation Study}
To answer RQ3, we conduct an ablation study to examine the contribution of key components in \ours{}. Specifically, we assess three important designs in the framework, \ie the tree sampling-based best trajectory collection mechanism, the ideal trajectory construction mechanism, and the skill manager for skill maintenance. We remove each component separately and report the results in Table~\ref{tab:rq3}.

The results show that both skill abstraction and skill maintenance are crucial to the final performance improvements of \ours{}. Removing skill maintenance, implemented by the skill manager, leads to a clear drop in both IRE and TKQR. It indicates that simply adding skills is insufficient. In addition, the ideal trajectory construction mechanism for skill abstraction also plays an important role. When this mechanism is removed and sampled trajectories are directly used, the performance drops significantly. This suggests that constructing ideal trajectories and leveraging comparison-based learning can promote more effective skill accumulation and improve the overall effectiveness of requirements elicitation interviews. We also observe that removing the sampling trajectory mechanism reduces performance, which shows the importance of trajectory exploration and failed experiences. These results suggest that the proposed designs work together to support effective skill accumulation and provide useful insights into the evolution of intelligent agents for requirements engineering.

\begin{table}[t]
    \centering
    \caption{Ablation studies on ReqElicitGym.}
    \begin{tabular}{lcc}
    \toprule
    \textbf{Approach} & \textbf{IRE} & \textbf{TKQR} \\
    \midrule
    \ours{} & 0.75 & 0.66\\  \midrule
    \textbf{Ablations on Skill Induction} &  &   \\
    \quad w/o Ideal Trajectory  & 0.27 & 0.30\\
    \quad w/o Current Best Trajectory & 0.32 & 0.58 \\ \midrule
    \textbf{Ablations on Skill Maintenance} & & \\
    \quad w/o Skill Maintenance & 0.44 & 0.40\\
    \bottomrule
    \end{tabular}
    \label{tab:rq3}
\end{table}

\begin{table}[t]
\centering
\caption{Performance of backbone LLMs before (\ie General Prompt) and after applying \ours{}.}
\begin{tabular}{lcc}
\toprule
\textbf{Backbone LLM} & \textbf{IRE} & \textbf{TKQR} \\
\midrule
Claude Opus 4.5 + \ours{} & 0.08 $\rightarrow$ 0.64& 0.19 $\rightarrow$ 0.72\\
Gemini 3 Flash + \ours{} & 0.11 $\rightarrow$ 0.64& 0.11 $\rightarrow$ 0.75\\
DeepSeek V3.2 + \ours{} & 0.32 $\rightarrow$ 0.76& 0.35 $\rightarrow$ 0.74\\
Kimi K2.5 + \ours{} & 0.19 $\rightarrow$ 0.57& 0.33 $\rightarrow$ 0.70\\
GLM-4.7 + \ours{} & 0.15 $\rightarrow$ 0.33& 0.24 $\rightarrow$ 0.51\\
Qwen3 235B + \ours{} & 0.13 $\rightarrow$ 0.52& 0.22 $\rightarrow$ 0.69\\
\bottomrule
\end{tabular}
\label{tab:rq4}
\end{table}

\subsection{RQ4: Cross-LLM Skill Transferability}
To answer RQ4, we further examine whether the skills accumulated by \ours{} can be effectively transferred to interviewer agents built upon different LLMs. Specifically, we replace the backbone model of the interviewer agent used in RQ1 (\ie GPT-5.1) with several representative LLMs and evaluate their performance. The detailed results are presented in Table~\ref{tab:rq4}.

The results show that \ours{} demonstrates good generalizability across interviewer agents supported by different LLMs, while consistently maintaining strong elicitation performance. This suggests that the accumulated interview skills are not tightly bound to a specific model and can be reused across different interviewer agents. This finding further highlights the potential of separating skill accumulation from the backbone model itself, which may provide a practical way to enhance a broad range of requirements engineering agents.
At the same time, we observe that the performance of \ours{} still varies across different backbone models. For example, DeepSeek V3.2 achieves the best IRE, while Gemini 3 Flash obtains the highest TKQR. One possible explanation is that different LLMs vary in their ability to understand, follow, and execute the accumulated skills during multi-turn requirements elicitation interviews. Since the effective use of skills requires both instruction following and context-sensitive questioning, the final performance still depends on the intrinsic capabilities of the underlying backbone model.

\subsection{RQ5: Generalizability to Another Software Domain}

\begin{figure}
    \centering
    \includegraphics[width=0.999\linewidth]{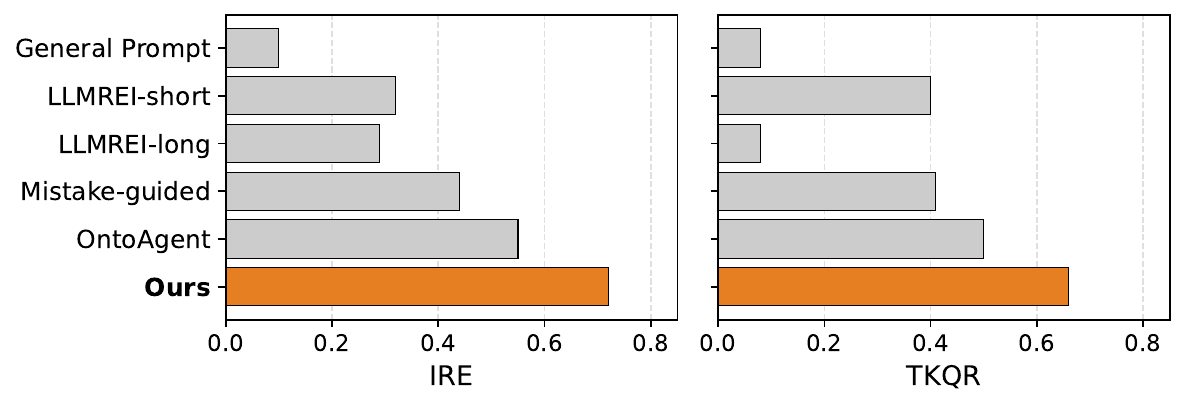}
    \caption{Performance on the desktop-utility domain.}
    \label{fig:rq5}
\end{figure}

To answer RQ5, we evaluate \ours{} on the desktop-utility domain using a leave-one-out protocol, as described in Section~\ref{subsec:dataset}. We compare \ours{} with baselines. The detailed results are shown in Figure~\ref{fig:rq5}.

The results show that \ours{} also generalizes to the desktop-utility domain, achieving an average IRE of 0.72 and a TKQR of 0.66 across the three held-out software systems. \ours{} substantially outperforms the strongest competitor by 31\% in IRE and 32\% in TKQR. Notably, this advantage is larger than that observed on the web domain (Table~\ref{tab:rq1}), suggesting that \ours{} adapts to new domains more flexibly than pre-defined structures. IRE is slightly lower on desktop utilities than on web applications (0.72 versus 0.75), while TKQR is 0.66 in both domains. Nonetheless, the consistent advantage across baselines indicates that the skill-accumulation methodology of \ours{} is not specific to the web domain, and can be applied to construct effective interviewer agents in other software domains.

\subsection{RQ6: Analysis for Accumulated Skills}

To answer RQ6, we further analyze the structure and composition of the skills accumulated by \ours{}. By examining the constructed skill bank, we observe that it contains a set of reusable interview strategies. Figure~\ref{fig:rq6_examples} presents two representative examples.

By inspecting the bank, we find that \ours{} produces a structured skill bank rather than an ever-growing prompt cookbook. General skills cover requirement probing, dimension pivoting, and interview termination. Domain-specific skills consist of a few trigger rules. We further inspect concrete strategies to understand what the skills encode. As shown in Figure~\ref{fig:rq6_examples}, general skills capture cross-domain interviewing strategies that are independent of any particular application. Such strategies are absent from prompt-based baselines, which helps explain why \ours{} achieves higher TKQR. In contrast, domain-specific skills encode follow-up rules in the form of trigger rules. Unlike ontologies derived from domain-specific requirements texts (\ie OntoAgent~\cite{jin2026ontointerview}), these rules are induced from the contrast between the current best trajectory and the ideal trajectory. Thus they reflect mistakes the agent actually made rather than knowledge the designer assumed. Together, these observations indicate that \ours{} accumulates interpretable skills, providing an explanation of where the elicitation gains of \ours{} come from.

\begin{figure}[t]
\centering
\begin{tcolorbox}[
  enhanced,
  width=\columnwidth,
  colback=white,
  colframe=black!50,
  boxrule=0.6pt,
  arc=1.5mm,
  boxsep=1mm,
  left=1.2mm,
  right=1.2mm,
  top=1mm,
  bottom=1mm
]
\small
\textbf{A Strategy in General Skill:} After multiple consecutive turns focused on a single dimension without eliciting new requirements, pivot to an uncovered dimension rather than continuing to deepen the current one.
\vspace{0.8mm}
\hrule
\vspace{0.8mm}
\textbf{A Strategy in Domain-Specific Skill:} When the user mentions \textit{no design preference}, \textit{clean}, \textit{professional}, or \textit{simple}, ask about specific color preferences for backgrounds and container styling.
\end{tcolorbox}
\caption{Examples of strategies in the skill bank.}
\label{fig:rq6_examples}
\end{figure}

\section{Discussion \& Threats to Validity}

\subsection{Discussion}

\textbf{Towards More Realistic Evaluation.} Existing academic interview benchmarks~\cite{jin2026reqelicitgym} and agents~\cite{jin2026ontointerview} assume the stakeholder holds a fixed pool of implicit requirements to be uncovered. However, empirical studies suggest that requirements are co-created during the interaction rather than passively collected by the interviewer~\cite{ferrari2022requirements}. We view this co-creation setting as a natural extension of \ours{}. The skills accumulated in \ours{} encode not only what to ask but also when to pivot and how to probe emerging concepts, which align with the behaviors that a co-creation setting rewards. As future work, we plan to construct a new evaluation gym with dynamic stakeholder simulators~\cite{chen2024persona}~\cite{wang2024rolellm} and evaluate \ours{} in it, where we expect the advantage of experience-driven skill accumulation over prompt-based agents to widen.

\textbf{Towards Holistic Interview Quality.} \ours{} is evaluated along the dimension of implicit requirement elicitation. However, real-world interviews pursue broader goals. Prior work~\cite{bano2019teaching} identifies interviewer mistakes such as neglecting other stakeholders or external systems. Besides, real interviews also involve pacing, empathy, and conversational guidance~\cite{donati2017common}~\cite{ferrari2020sapeer}, which are difficult to quantify with a single coverage-oriented metric. We view these additional quality dimensions as a natural fit for \ours{}. \ours{} may naturally accommodate skills targeting rapport, pacing, or stakeholder scoping once such signals are available in the practice loop. As future work, we plan to develop richer evaluation rubrics~\cite{chen2026holistic}~\cite{hashemi2024llm} and extend \ours{} to accumulate skills along these dimensions. We expect \ours{} to move beyond coverage and reflect the full quality space of an interview.

\subsection{Threats to Validity}
\textbf{Construct Validity.} Construct validity concerns the relationships between treatment and outcome. Potential threats mainly arise from the evaluation metrics and datasets used. First, the selected metrics may not fully capture all qualitative aspects of interview performance. To mitigate this threat, we adopt two complementary quantitative metrics (\ie IRE and TKQR). Second, the benchmark relies on simulated stakeholders, which may differ from real users. To mitigate this threat, we further evaluate \ours{} in a real-world elicitation setting with human stakeholders (RQ2).

\textbf{Internal Validity.} Internal validity addresses potential threats to the way the study was conducted. First, LLM-based approaches may be influenced by model configurations and evaluation settings. To mitigate this, all interview agents use greedy decoding and a uniform 20-turn budget. Second, baseline implementations may introduce bias. To mitigate this, we follow the original prompt designs and settings reported in the corresponding studies.

\textbf{External Validity.} External validity considers the generalizability of our findings. A primary threat comes from the evaluation datasets. Although we evaluate \ours{} on two domains (\ie web applications and desktop utilities), the two domains do not exhaust the diversity of software systems encountered in real-world requirements engineering.

\section{Conclusion}

In this paper, we proposed \ours{}, the first experience-driven framework for improving requirements interviewer agents through skill accumulation. Unlike prior approaches that rely on manually designed prompts, \ours{} enables interviewer agents to progressively acquire interview skills from elicitation experience. It synthesizes practice scenarios, constructs ideal trajectories, and accumulates skills to guide interviews. Experiments on academic benchmarks and real-world elicitation show that \ours{} consistently improves the effectiveness of requirements interviews. We believe this work demonstrates the potential of experience-driven improvement for LLM-based requirements interviewer agents. We hope it can inspire future research on self-improving agents for requirements engineering.

\section{Data Availability}

Our source code and experimental data are available at \url{https://anonymous.4open.science/r/InterviewEvo}. We hope to enable
other researchers and practitioners to use it in their work.

\bibliographystyle{IEEEtran}
\bibliography{main}
\end{document}